%% file: paper.tex
\RequirePackage[T1]{fontenc}
\documentclass[letterpaper,journal]{IEEEtran}
\usepackage{amsmath,amssymb,booktabs,graphicx,cite,url}
\usepackage{pgfplots}
\usepgfplotslibrary{groupplots}
\pgfplotsset{compat=1.17}
\usepackage[hidelinks]{hyperref}
\newenvironment{proof}{\IEEEproof}{\endIEEEproof}
\newtheorem{definition}{Definition}
\newtheorem{theorem}{Theorem}
\newtheorem{proposition}[theorem]{Proposition}
\newtheorem{corollary}[theorem]{Corollary}
\newcommand{\given}{\mkern2mu\mathord{\vert}\mkern2mu}
\newcommand{\E}{\mathbb E}

\newcommand{\C}{\mathcal C}
\newcommand{\CC}{\mathfrak C}
\newcommand{\CN}{\mathcal{CN}}
\newcommand{\pos}[1]{\left[#1\right]_+}
\DeclareMathOperator{\tr}{tr}

\title{Short-Packet Communication With Noisy Stop Feedback:\\ Fundamental Bounds and Explicit Codes}
\author{Johan {\"O}stman\thanks{Independent Researcher. ChatGPT assisted with drafting, editing, and checking the manuscript exposition.}}
\hypersetup{pdftitle={Short-Packet Communication With Noisy Stop Feedback: Fundamental Bounds and Explicit Codes},pdfauthor={Johan {\"O}stman}}
\begin{document}
\raggedbottom
\maketitle
\begin{abstract}
On a busy link, an extra round spent on one packet can delay the next. With noisy stop feedback, a false acknowledgment can lose a packet, and a missed one can keep the transmitter busy after decoding. We investigate the fundamental limits of communication with noisy stop feedback by deriving finite-blocklength converse and achievability bounds on mean transmitter service at a given packet error target and deadline. For the converse, hypothesis tests limit how often the receiver can make correct and incorrect decisions by each round, and the feedback law relates those decisions to when the transmitter stops. For achievability, we tighten random-coding bounds and construct explicit codes for binary-input AWGN and Rayleigh fading. The converse and random-coding bounds also cover burst timing offsets that are shared across a packet or drawn independently each round. At the tested operating points on the reference layouts, the quadratic-residue code falls between the converse and the random-coding bound in binary-input AWGN. In Rayleigh fading with known timing, the parity code's mean service is about 6 channel uses above the random-coding bound.
\end{abstract}

\section{Introduction}
\IEEEPARstart{I}{n} 5G New Radio downlink hybrid automatic repeat request (HARQ), a receiver can combine a scheduled retransmission with buffered observations after reporting a decoding failure~\cite[Sec.~5.3.2.2]{nrmac}. Variable-length stop-feedback (VLSF) coding models how this exchange ends. Once the receiver decodes the message, it sends an acknowledgment so the transmitter can move on~\cite{queue}. For reliable delivery within a deadline~\cite{imt2030}, a noisy acknowledgment poses a dilemma. Stopping too soon can lose the packet, while continuing after decoding costs another round.

Östman \emph{et al.}~\cite{ostman} showed how much mean service time suffices with a threshold decoder at a given deadline and error target. Their bound left open how much a different encoder or receiver could save. We derive a converse, tighten the achievability bound and construct explicit codes to measure how closely their service times approach these limits.

The contributions are listed below.
\begin{enumerate}
\item \emph{Converse.} We derive a new finite-blocklength converse for VLSF codes with noisy stop feedback (Theorem~\ref{thm:main}). For a given channel, round layout and feedback law, it lower-bounds the mean transmitter service time of every code meeting the deadline and error target. This complements the achievability bound of Östman \emph{et al.}~\cite{ostman}. Fixing a prefix or codebook can sharpen the converse.
\item \emph{Achievability.} Our bound improves on the best known random-coding bound for this noisy stop-feedback model, derived by Östman \emph{et al.}~\cite{ostman}. For the numerical comparisons we fix 30-bit packets, an eight-round deadline and a packet error target of $10^{-5}$. In Rayleigh fading with known timing and 6~dB on both links, their bound~\cite[eq.~(27)]{ostman} gives 106.75 channel uses per packet. Fig.~\ref{fig:service-tradeoffs}(b) shows how our predictive decoder lowers this bound to 93.85 on the same layout.
\item \emph{Synchronization.} Both bounds cover shared and independent burst offsets. At 10~dB in Rayleigh fading, independent offsets cost our seven-pilot receiver an estimated 1.06 uses per packet over known timing with the same guard.
\item \emph{Explicit codes.} We construct a binary quadratic-residue code for the binary-input Gaussian channel and a quaternary parity code for Rayleigh fading. At 0~dB the Gaussian code achieves 125.805 uses, below the random-coding bound of 138.62. At 6~dB with known timing the Rayleigh code achieves 99.911 uses on the original layout, within 8.879 uses of the converse for that encoder.
\item \emph{Where redesign helps.} In binary-input AWGN at 0~dB, fixing the 82-symbol prefix, layout and feedback detector leaves less than one channel use to save. In Rayleigh fading with known timing at 6~dB, moving pilot slots to feedback improves on the best service possible on the original layout with a stationary detector. On that original layout at 10~dB, perfect feedback saves at least 5.158 uses even when the noisy system can redesign its encoder and stationary detector.
\end{enumerate}

\section{Related Work}

\emph{Stop feedback and decoding opportunities.}
Polyanskiy, Poor, and Verdú~\cite{ppv} showed that, for a given payload and error target, variable-length coding with noiseless stop feedback can use fewer forward channel symbols on average than fixed-length coding. Their converse allows full feedback. Under the discrete-channel assumptions of~\cite[Th.~6]{ppv}, it bounds the time to reach a posterior threshold and the remaining time to meet the error target. With limited decoding opportunities, Yang \emph{et al.}~\cite{yang} optimized their spacing, and Yavas \emph{et al.}~\cite[Th.~9]{yavas} gave a sequential-testing converse for prescribed decision times. Sun \emph{et al.}~\cite{sunSparse} jointly optimized decoding instants and thresholds by saddlepoint approximation, switching to maximum-likelihood (ML) decoding at the deadline as our Rayleigh receiver does. Noisy feedback can separate decoding from transmitter release, affecting ARQ throughput and outage~\cite{harq}. We bound how often a correct decision is possible by each prescribed round and use the feedback law to bound mean service under the deadline and error criterion of~\cite{ostman}.

\emph{Early declarations and decoding errors.}
Declaring early can save a round at the risk of an undetected error. Forney's erasure decoder~\cite{forney} weighs that choice by comparing a candidate's likelihood with the sum over its rivals, and Tan and Moulin~\cite{tan} characterized second-order rates under separate undetected and total error constraints. For Gaussian VLSF, Papoutsidakis \emph{et al.}~\cite{papoutsidakis} turn a conditional error bound for minimum-distance decoding into a stopping rule. To constrain all such decisions, our converse applies the fixed-length meta-converse~\cite{ppvmeta} and its Bayesian interpretation~\cite{vazquez} to selected first-decision times on prefixes of one codebook.

\begin{figure}[!t]
\centering
\input{figures/burst-synchronization.tex}
\caption{Burst alignment under the delay models of Kislal \emph{et al.}~\cite{kislal}. P marks the pilots and FB the feedback interval. The dashed lines in (b) and (c) mark the first-round offset.}
\label{fig:burst-synchronization}
\end{figure}
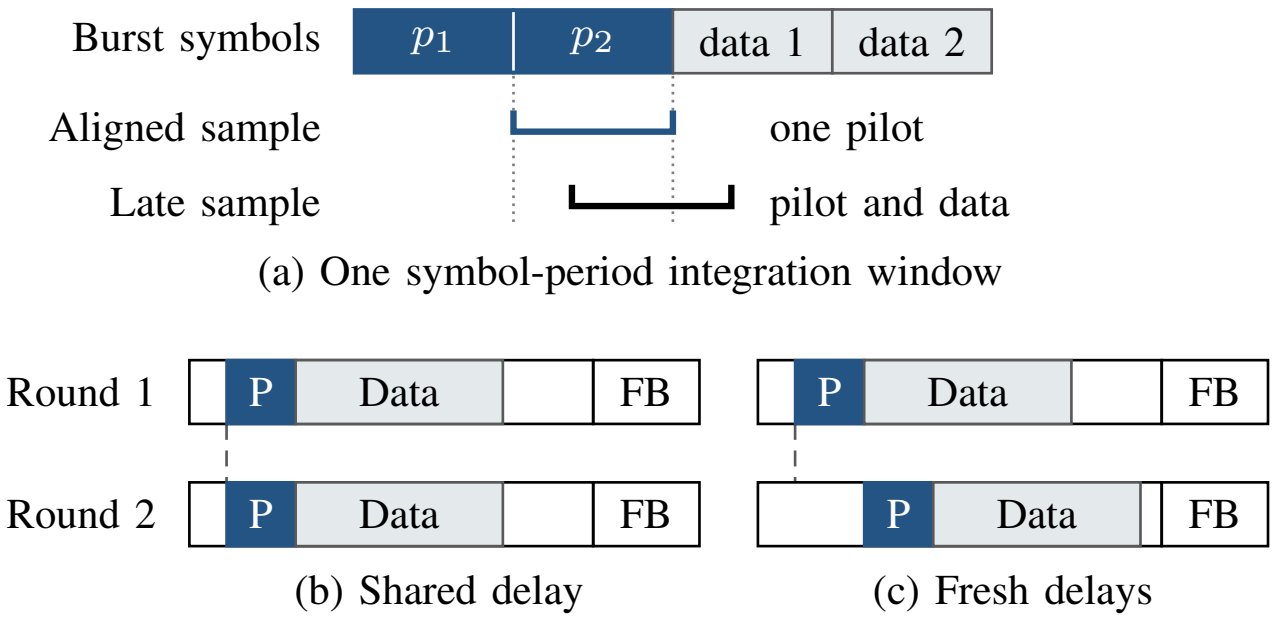

\emph{Channel estimation and timing acquisition.}
With independent block fades, pilots aid channel estimation at the expense of data symbols~\cite{pilot,mimo}. For temporally correlated fading, Sun \emph{et al.}~\cite{sunFading} derive a stopping rule from a pathwise lower bound on information density. Massey~\cite{massey} studied synchronization with a sync word in random binary data, and Lancho \emph{et al.}~\cite{joint} studied joint detection and decoding with uncertain packet presence. Here each active round contains a burst. For a fixed block count, Kislal \emph{et al.}~\cite{kislal} found that channel-estimation pilots sufficed for acquisition at their tested shared-delay operating points, whereas per-block acquisition incurred an SNR penalty. We use their waveform and the delay models in Fig.~\ref{fig:burst-synchronization}(b) and (c), allowing a decision after each burst.

\section{System Model}\label{sec:model}
We consider a transmitter that sends one of $M$ equiprobable messages over a noisy forward channel in at most $L$ rounds. After each block, the receiver requests another or sends an acknowledgment (ACK). Feedback noise can make the transmitter stop before the receiver decodes or continue afterward. We measure transmitter service by the total channel uses spent on the packet.

\begin{definition}[Noisy stop-feedback code]\label{def:code}\normalfont
An $(M,\ell,\epsilon)$ code has $M$ messages, mean service budget $\ell$ uses per offered packet and error target $\epsilon$. Fix the channels, feedback signaling and detector. Each round costs $b$ uses for $n$ forward symbols, $n_f$ feedback symbols and any guard. The uniform message $W\in[M]=\{1,\ldots,M\}$, shared seed $U$ and private receiver seed $V$ are mutually independent and independent of the channels.

The shared seed determines activation $A=a(U)\in\{0,1\}$. A drop ($A=0$) costs zero uses and counts as an error. In each round $r$ reached, the encoder sends $x_r(U,W)\in\mathcal X^n$. At seed $u$, the tuples $(x_1(u,w),\ldots,x_t(u,w))$ over $w$ form the prefixes of codebook $\C(u)$. For real or complex inputs with energy budget $\rho$ per symbol, each block satisfies
\begin{equation}
  \|x_r(u,w)\|^2\le n\rho \qquad \text{for every }r,u,w. \label{eq:cap}
\end{equation}
Let $Y_r$ be the receiver's forward observation in round $r$. From $Y^t=(Y_1,\ldots,Y_t)$ the receiver computes $\delta_t(U,Y^t,V)\in[M]\cup\{\mathrm{c}\}$ and sends \textsc{continue} on $\mathrm{c}$. A declaration fixes its estimate, and it sends \textsc{stop} from that round onward.

The transmitter stops at the first detected ACK or the deadline. Following~\cite{ostman}, let $p_{\rm cs}$ be the probability of detecting \textsc{stop} given \textsc{continue}, and $p_{\rm sc}$ the probability of detecting \textsc{continue} given \textsc{stop}. Write $q=1-p_{\rm cs}$ for the probability of detecting a \textsc{continue} correctly. Feedback noise is independent across rounds and of the forward experiment, message and seeds. Write $\tau_{\rm tx}$ for the number of rounds used (zero on a drop) and $P_{\rm c}$ for the probability of a correct declaration by release. We require $b\E[\tau_{\rm tx}]\le\ell$ and $1-P_{\rm c}\le\epsilon$.
\end{definition}

A missed ACK can keep the transmitter busy after decoding. Each extra round costs $b$ uses. We therefore seek the smallest mean service time per offered packet that meets the error target.

\begin{definition}[Optimal mean service time]\label{def:optimal-code}\normalfont
For a given encoder class, $M$, deadline, layout, channels and feedback detector, $\ell^*(\epsilon)$ is the infimum of $\ell$ over admissible $(M,\ell,\epsilon)$ codes. A code attaining it is optimal.
\end{definition}
Fixing a prefix leaves the later blocks and decoder free. The seed can randomize policies within a design. Taking the infimum of $\ell^*(\epsilon)$ over admissible layouts and detectors then gives the design optimum.

\emph{Burst timing.} A receiver that recognizes a new packet~\cite[Def.~1]{ostman} may still be uncertain where each burst starts. Following the waveform model of~\cite[Sec.~II]{kislal}, each forward symbol weights a pulse in a continuous-time burst. An unknown delay shifts the entire burst inside the guarded observation window $Y_r$. A misaligned receive window can mix a pilot with the next data symbol, as Fig.~\ref{fig:burst-synchronization}(a) shows. To meet the error target, the receiver may then need another burst before declaring. Each extra round reached costs $b$ uses, including the guard. Earlier bursts can help align later ones when the offset is shared across the packet (panel~b). With fresh timing, each round draws its offset independently (panel~c). In both models the offsets are independent of the message, fading and noise.

\section{Converse Framework}\label{sec:converse}
For an active packet let $T$ be the first declaration round if all $L$ blocks were sent, with $T=\infty$ for no declaration. Given $T=r$, reaching round $r$ requires $r-1$ correctly detected \textsc{continue} signals. Each later round requires another missed ACK. Summing the probabilities of reaching each round gives the mean number of transmitter rounds $g_r=\E[\tau_{\rm tx}\given A=1,T=r]$.
\begin{equation}
 g_r=\textstyle\sum_{k=0}^{r-1}(1-p_{\rm cs})^k+(1-p_{\rm cs})^{r-1}\sum_{k=1}^{L-r}p_{\rm sc}^k.\label{eq:cost}
\end{equation}
Without a declaration the conditional mean is $g_L$, since every reply before the deadline is \textsc{continue}.

Write $\widehat W$ for the declared message on the uninterrupted path. Per offered packet, the probability of a correct first declaration in round $r$ is $p_r^{\rm c}=\Pr(A=1,T=r,\widehat W=W)$, and that of a wrong first declaration is $p_r^{\rm w}=\Pr(A=1,T=r,\widehat W\ne W)$. Activation without a declaration has probability $p_\infty=\Pr(A=1,T=\infty)$. Averaging over these outcomes gives
\begin{subequations}\label{eq:physical}
\begin{align}
 P_{\rm c}&=\textstyle\sum_{r=1}^L (1-p_{\rm cs})^{r-1} p_r^{\rm c},\label{eq:code-success}\\
 b\E[\tau_{\rm tx}]&= b\Big[\textstyle\sum_{r=1}^L g_r(p_r^{\rm c}+p_r^{\rm w})+g_L p_\infty\Big].\label{eq:code-service}
\end{align}
\end{subequations}
\subsection{Prefix testing with continuation}
For a fixed codebook $\C$, the Polyanskiy--Poor--Verdú meta-converse~\cite[Th.~27]{ppvmeta} tests $P=P^\C_{WY^t}$ against $Q=P_WQ_{Y^t}$ by comparing $W$ with the label decoded from $Y^t$. Without continuation, a match has probability $1-\epsilon_t$ under $P$ for error $\epsilon_t$, and $1/M$ under $Q$ by independence. Since $\beta_\alpha(P,Q)$ minimizes acceptance under $Q$ among tests accepting with probability at least $\alpha$ under $P$,
\begin{equation}
 M\,\beta_{1-\epsilon_t}(P,Q)\le 1.
\end{equation}

Let $\pi_{\rm c}$ and $\pi_{\rm w}$ be the probabilities of correct and wrong declarations at prefix $t$ under $P$. The third outcome is continuation, so $\pi_{\rm c}+\pi_{\rm w}=1-P[\delta_t=\mathrm c]$. Whether the decoder declares depends only on $(Y^t,V)$, whose law is the same under $P$ and $Q=P_WP^\C_{Y^t}$. Under $Q$, the uniform $W$ is independent of the declared label. Hence the match test accepts with probability $(\pi_{\rm c}+\pi_{\rm w})/M$ under $Q$ and $\pi_{\rm c}$ under $P$. By the definition of $\beta$,
\begin{equation}\label{eq:selective-beta}
 M\,\beta_{\pi_{\rm c}}(P,Q)\le \pi_{\rm c}+\pi_{\rm w} .
\end{equation}

\subsection{Combining prefix tests across rounds}
To bound $\pi_{\rm c}$ at a given $\pi_{\rm w}$, assign rewards $(1,-\eta,0)$ to correct, wrong and deferred decisions, respectively, with $\eta\ge0$. For $\Pi_{\C,t}=\max_w\Pr(W=w\given Y^t,\C)$ and $[x]_+=\max(x,0)$, the maximum mean reward is
\begin{equation}\label{eq:prefix}
 \mathcal R_{\C}(t,\eta)=\sup_{\delta_t}(\pi_{\rm c}-\eta\pi_{\rm w})
 =\E_{P}\pos{(1+\eta)\Pi_{\C,t}-\eta}.
\end{equation}
The maximum a posteriori (MAP) label earns $(1+\eta)\Pi_{\C,t}-\eta$ and continuation earns zero. Thus $\pi_{\rm c}\le\eta\pi_{\rm w}+\mathcal R_\C(t,\eta)$. Section~\ref{sec:prefix-evaluation} uses \eqref{eq:selective-beta} to upper-bound $\mathcal R_\C$ for every $\eta\ge0$. For $\eta\ge1$ the bound is exact and Forney's test~\cite{forney} attains it.

Let $\CC$ contain all admissible codebooks, all completions of a prescribed prefix, or a single specified codebook. For finitely many rounds $1\le t_i\le L$, penalties $\eta_i\ge0$ and weights $\boldsymbol\theta=(\theta_i)_i\ge0$, set
\begin{equation}
 H(\boldsymbol\theta)=\sup_{\C\in\CC}\sum_i\theta_i \mathcal R_{\C}(t_i,\eta_i).       \label{eq:joint}
\end{equation}
The same codebook supplies every prefix.

\subsection{From prefix decisions to average service time}
Let $d=\Pr(A=0)$. Count only first declarations in round $r$. Averaging $\pi_{\rm c},\pi_{\rm w}$ in \eqref{eq:prefix} over active seeds and multiplying by $1-d$ gives $p_r^{\rm c},p_r^{\rm w}$. Thus $\mathcal R_\C(r,\eta)\le h$ throughout $\CC$ implies $p_r^{\rm c}\le\eta p_r^{\rm w}+(1-d)h$. More generally, test $i$ counts first declarations in $I_i\subseteq\{1,\ldots,t_i\}$. For $h\ge H(\boldsymbol\theta)$,
\begin{equation}\label{eq:row}
 \sum_i\theta_i\sum_{r\in I_i}(p_r^{\rm c}-\eta_i p_r^{\rm w})\le (1-d)h .
\end{equation}

Drops, first declarations and active packets with no declaration exhaust the offered packets. Success in round $r$ requires a correct first declaration and survival of $r-1$ \textsc{continue} replies. Requiring success probability at least $1-\epsilon$ gives
\begin{gather}
 d+p_\infty+\sum_{r=1}^L(p_r^{\rm c}+p_r^{\rm w})=1,\label{eq:mass}\\
 \sum_{r=1}^L (1-p_{\rm cs})^{r-1}p_r^{\rm c}\ge 1-\epsilon .\label{eq:target}
\end{gather}
Let $\mathcal F_\epsilon$ be the set of nonnegative masses satisfying \eqref{eq:row}--\eqref{eq:target}, with $d=0$ if dropping is unavailable.

\begin{theorem}\label{thm:main}
For class $\CC$ and the specified layout and feedback law, the optimal mean service time of Definition~\ref{def:optimal-code} satisfies
\begin{equation}\label{eq:LP}
 \ell^*(\epsilon)\;\ge\;
 \min_{\mathcal F_\epsilon}
 b\Big[\textstyle\sum_{r=1}^L g_r(p_r^{\rm c}+p_r^{\rm w})+g_Lp_\infty\Big],
\end{equation}
with $g_r$ from \eqref{eq:cost}. If $\mathcal F_\epsilon$ is empty, the target is infeasible.
\end{theorem}
\begin{proof}
Take any admissible code. Its outcomes exhaust all packets, giving \eqref{eq:mass}. Its success probability in \eqref{eq:code-success} meets \eqref{eq:target}. To verify \eqref{eq:row}, fix an active seed $u$. The prefix $Y^{t_i}$ on the uninterrupted path and the private seed $V$ determine the receiver's decisions through $t_i$. Test $i$ returns the first declared label if $T\in I_i$ and continues otherwise. By \eqref{eq:prefix}, its mean reward is at most $\mathcal R_{\C(u)}(t_i,\eta_i)$.

All tests use $\C(u)$, so \eqref{eq:joint} bounds their weighted mean reward by $H(\boldsymbol\theta)\le h$. Drops earn zero, so averaging over $U$ gives at most $(1-d)h$ per offered packet. Test $i$ counts only rounds in $I_i$, giving mean reward $\sum_{r\in I_i}(p_r^{\rm c}-\eta_i p_r^{\rm w})$ per offered packet. Summing with weights $\theta_i$ gives \eqref{eq:row}.

For $T=r$, the mean service $bg_r$ is weighted by $p_r^{\rm c}+p_r^{\rm w}$, the probability of either declaration in that round. Summing over $r$ and adding $bg_Lp_\infty$ for active packets without a declaration gives \eqref{eq:code-service}, since drops cost zero. The code's probabilities lie in $\mathcal F_\epsilon$, so the minimum in \eqref{eq:LP} is at most its mean service. Taking the infimum over allowed layouts and detectors lower-bounds the design optimum.
\end{proof}
At the deadline a wrong declaration and an erasure cost the same. Their rewards in test $i$ are $-\eta_i$ and zero if $L\in I_i$.

\subsection{Evaluating the prefix reward}\label{sec:prefix-evaluation}
For a fixed codebook, let $P_w$ have prefix density $p_w$ and let $B_w$ be the MAP region for label $w$, with ties assigned to one label.
\begin{proposition}\label{prop:testing}
For $k\ge0$, let $D_k(P\|Q)=\int(p-kq)_+\,\mathrm d\nu$ under a common dominating measure. For $\eta\ge1$,
\begin{equation}\label{eq:divergence}
 \mathcal R_{\C}(t,\eta)=(1+\eta)
 D_{M\eta/(1+\eta)}(P^{\C}_{WY^t}\|P_W P^{\C}_{Y^t}).
\end{equation}
For every $\eta\ge0$, with $O_w=\sum_{v\ne w}p_v/p_w$,
\begin{equation}\label{eq:rival-payoff}
 \mathcal R_{\C}(t,\eta)=\frac1M\sum_w\E_{P_w}
 [\mathbf 1_{B_w}(Y^t)(1-\eta O_w(Y^t))_+] .
\end{equation}
\end{proposition}
\begin{proof}
On $B_w$, the integrand of \eqref{eq:prefix}, multiplied by the output density, is $(p_w-\eta\sum_{v\ne w}p_v)_+/M$. Integrating gives \eqref{eq:rival-payoff}. With respect to $P^\C_{Y^t}$ and counting measure, the densities in \eqref{eq:divergence} are the message posterior and $1/M$. The scaled divergence sums the positive rewards over labels. For $\eta\ge1$, the posterior cutoff $\eta/(1+\eta)$ is at least $1/2$, so at most one label has positive reward. The sum then equals the MAP reward in \eqref{eq:prefix}.
\end{proof}
To bound the reward from above, keep any subset of rivals in $O_w$ and omit the requirement $Y^t\in B_w$. Both changes can only increase the integrand. This lets us evaluate an upper bound without finding the ML word or enumerating all rivals. When we estimate the larger expectation by sampling, we use an upper confidence limit as the reward cap. We choose the limits jointly across the tests and combine the caps to obtain $h$ in \eqref{eq:row}.

\subsection{Pairwise and group bounds on prefix reward}
Pairwise tests can bound the prefix reward uniformly over $\CC$ and thereby supply $h$ in \eqref{eq:row}.

\begin{proposition}\label{prop:pair}
For $M\ge2$ and $k=(M-1)\eta$,
\begin{equation}
 \mathcal R_{\C}(t,\eta)\le \frac{1}{M(M-1)}\sum_{w\ne v}D_k(P_w\|P_v), \label{eq:pair}
\end{equation}
where the sum is over ordered pairs in $[M]$. For a partition of $[M]$ into nonempty groups $G$, let $\C|_G$ retain only the messages in $G$, with uniform prior. Then
$\mathcal R_{\C}(t,\eta)\le\sum_G |G|\mathcal R_{\C|_G}(t,\eta)/M$.
\end{proposition}
\begin{proof}
On the cell declaring $w$, the utility density times $M$ is $p_w-\eta\sum_{v\ne w}p_v$. Its integral is bounded by the integral of its positive part. Convexity bounds this by the average of $\int(p_w-kp_v)_+$ over $v\ne w$. Sum over $w$. For the partition, reveal the true group. The decoder can keep each within-group decision and erase every outside-group declaration, which could only have been wrong. The optimal informed decoder has the stated weighted utility.
\end{proof}
When combining prefixes in \eqref{eq:joint}, their distance histograms or Gram matrices must admit common message labels and extensions. Maximizing over a larger set preserves the bound. A measured spectrum applies to a whole class only if it holds throughout that class.

\subsection{Prefix laws for shared and fresh delays}\label{sec:converse-timing}
For message $w$ and offset $s$, $p_{wr}(y_r\given s)$ denotes the density of the round-$r$ observation $Y_r$ under a common measure. Assume the observations are independent given the message and offsets. Average over the offset law $\mu$ once for a shared offset and round by round for independent offsets. This gives
\begin{align}
 p_w^{\rm shared}(y^t)&=\int\prod_{r=1}^t p_{wr}(y_r\given s)\,\mu(\mathrm d s),\label{eq:shared-density}\\
 p_w^{\rm fresh}(y^t)&=\prod_{r=1}^t\int p_{wr}(y_r\given s)\,\mu(\mathrm d s).\label{eq:fresh-density}
\end{align}
At a given observation $y^t$, divide each message density by $\sum_v p_v(y^t)$ to get its posterior. Use the largest posterior in \eqref{eq:prefix} to bound correct and wrong first declarations through round $t$. Theorem~\ref{thm:main} then converts these prefix bounds into a lower bound on mean service. Section~\ref{sec:ray} gives the likelihoods for guarded Rayleigh bursts.

\input{achievability}
\input{channels}
\input{results}
\appendices
\input{appendices}

\bibliographystyle{IEEEtran}
\bibliography{references}
\end{document}

%% file: figures/burst-synchronization.tex
\begin{tikzpicture}[x=1pt,y=1pt,font=\footnotesize,
    every node/.style={inner sep=1pt},line width=.5pt]
\definecolor{pilotInk}{HTML}{245484}
\definecolor{payloadFill}{HTML}{E4E9EB}
\tikzset{pilot/.style={draw=pilotInk,fill=pilotInk,text=white},
         payload/.style={draw=black!65,fill=payloadFill}}
\node[anchor=east] at (65,0) {Burst symbols};
\foreach \start/\symbol in {70/$p_1$,100/$p_2$}{
  \path[pilot] (\start,-6) rectangle +(30,12);
  \node[text=white] at (\start+15,0) {\symbol};}
\foreach \start/\symbol in {130/data 1,160/data 2}{
  \path[payload] (\start,-6) rectangle +(30,12);
  \node at (\start+15,0) {\symbol};}
\draw[white] (100,-5.5)--(100,5.5);
\foreach \edge in {100,130} \draw[black!50,densely dotted]
  (\edge,-6.5)--(\edge,-35);
\node[anchor=east] at (65,-17) {Aligned sample};
\node[anchor=east] at (65,-31) {Late sample};
\draw[very thick,pilotInk] (100,-13)--(100,-17)--(130,-17)--(130,-13);
\draw[very thick] (111,-27)--(111,-31)--(141,-31)--(141,-27);
\node[anchor=west] at (147,-17) {one pilot};
\node[anchor=west] at (147,-31) {pilot and data};
\node at (122,-44) {(a) One symbol-period integration window};
\node[anchor=east] at (34,-66) {Round 1};
\node[anchor=east] at (34,-89) {Round 2};
\foreach \origin/\second in {39/7,146/20}{
  \begin{scope}[shift={(\origin,0)}]
    \draw[black!65,densely dashed] (7,-72)--(7,-83);
    \foreach \level/\delay in {-66/7,-89/\second}{
      \draw (0,\level-6) rectangle (76,\level+6);
      \path[pilot] (\delay,\level-6) rectangle +(13,12);
      \node[text=white] at (\delay+6.5,\level) {P};
      \path[payload] (\delay+13,\level-6) rectangle +(39,12);
      \node at (\delay+32.5,\level) {Data};
      \draw (76,\level-6) rectangle +(20,12);
      \node at (86,\level) {FB};
    }
  \end{scope}
}
\node at (86,-104) {(b) Shared delay};
\node at (194,-104) {(c) Fresh delays};
\end{tikzpicture}

%% file: achievability.tex
\section{Achievability Framework}\label{sec:ach}
We first evaluate a given codebook and causal receiver, then bound service and error for random coding.
\subsection{Evaluating a fixed code and receiver}
By \eqref{eq:physical}, the packet error probability and mean service conditional on activation are
\begin{subequations}\label{eq:active}
\begin{align}
 \epsilon_{\rm act}&=1-\sum_{t=1}^L (1-p_{\rm cs})^{t-1}\Pr(T=t,\widehat W=W\given A=1),\\
 \ell_{\rm act}&=b\,\E[g_{\min(T,L)}\given A=1].
\end{align}
\end{subequations}
Multiply the declared word's posterior $p_{\widehat W}(Y^t)/\sum_v p_v(Y^t)$ by $\mathbf 1_{\{T=t\}}$ and average over active paths to get the joint correct-declaration probability in \eqref{eq:active}. With hidden timing use \eqref{eq:shared-density} or \eqref{eq:fresh-density}. One can also count correct declarations directly. Independent dropping with probability $d$ gives error $d+(1-d)\epsilon_{\rm act}$ and mean service $(1-d)\ell_{\rm act}$.

\subsection{Random-coding bounds for threshold decoding}
Draw $M$ independent codewords from one input law. For a score function $s_t(x^t;y^t)$ on candidate prefixes, write $S_t=s_t(X^t;Y^t)$ for the true word and $\bar S_t=s_t(\bar X^t;Y^t)$ for a uniformly chosen rival. Let $\tau,\bar\tau$ be their first crossings of the threshold $\gamma$, with $\infty$ for no crossing. The decoder declares at the first crossing among all words, with a prescribed tie rule, and erases if none occurs by $L$. Let $E_{\rm win}$ be the event that the rival crosses first relative to the true word or has priority in a simultaneous crossing.

\begin{proposition}\label{prop:crossing}
Set $\epsilon_{\rm true}=1-\sum_{k=1}^L q^{k-1}\Pr(\tau=k)$. For any $J_t\ge\Pr(\bar\tau=t,E_{\rm win})$, the ensemble error and service on activation satisfy
\begin{subequations}\label{eq:crossing}
\begin{align}
 \epsilon_{\rm ens}&\le \epsilon_{\rm true}+(M-1)\sum_{t=1}^L q^{t-1} J_t,\\
 \ell_{\rm ens}&\le b\,\E[g_{\min(\tau,L)}].
\end{align}
\end{subequations}
The service inequality requires $q\ge p_{\rm sc}$.
\end{proposition}
\begin{proof}
With only the true word, delivery at its crossing $k$ requires the first $k-1$ feedback signals to survive. Relative to this baseline, the probability of losing that delivery to one rival is at most $q^{k-1}\Pr(\tau=k,E_{\rm win})$. On this event the rival crosses at $t\le k$, so $q^{k-1}\le q^{t-1}$. Sum over crossings and rivals. For service, the first crossing among all words is no later than $\tau$. The round costs are nondecreasing when $q\ge p_{\rm sc}$ since $g_{t+1}-g_t=q^{t-1}(q-p_{\rm sc})\sum_{j=0}^{L-t-1}p_{\rm sc}^j$.
\end{proof}
Östman \emph{et al.}~\cite[Th.~1]{ostman} use $J_t=\Pr(\bar\tau=t,\tau\ge t)$. Their numerical bound~\cite[eq.~(20)]{ostman} uses $\Pr(\bar\tau=t)$.

\subsection{Choosing among simultaneous crossings}
A tie in crossing time can occur even when the candidate scores differ.
\begin{proposition}\label{prop:ties}
Let $F_t=\{\bar\tau=t,\ \tau\ge t\}$. Compare two tie rules, one that ranks by label and one that ranks by score, then by label. The corresponding rival probabilities are
\begin{align}
 J_t^{\rm label}&=\Pr(\bar\tau=t<\tau)+\tfrac12\Pr(\bar\tau=\tau=t),\\
 J_t^{\rm score}&=\Pr(F_t,\bar S_t>S_t)+\tfrac12\Pr(F_t,\bar S_t=S_t).
 \label{eq:score-priority}
\end{align}
The two rules have identical service. For matched information density $s_t(x^t;y^t)=\log[p(y^t\given x^t)/p(y^t)]$, $J_t^{\rm score}\le J_t^{\rm label}$.
\end{proposition}
\begin{proof}
A strictly earlier rival crossing wins under either rule. On simultaneous crossings, label exchangeability gives half the tie mass to the rival when the rule compares labels. If the true word has yet to cross in round $t$, its score is below $\gamma$ and the rival has the higher score. This gives both formulas. On simultaneous crossings, fix the two prefixes and output. Swapping the transmitted and rival labels preserves their prior weight. If their output likelihoods are $p_1,p_2$, label priority incurs average loss proportional to $(p_1+p_2)/2$, and matched score priority to $\min(p_1,p_2)$ with the same factor. Integrating proves the ordering. Both rules declare in the first round with any crossing.
\end{proof}

\subsection{Random-coding bounds with a forced deadline decision}
Suppose the rival blocks are drawn independently from a full-support mass function $P_X$. Let $\pi_r(\cdot\given x^{r-1},y^r)$ be a probability mass function for each history. Use the same score for true and rival words, with
\begin{equation}
 e^{\bar S_t}=\prod_{r=1}^t\frac{\pi_r(\bar X_r\given\bar X^{r-1},Y^r)}{P_X(\bar X_r)} .
\end{equation}
\begin{proposition}\label{prop:forced}
For the threshold receiver through $L-1$ with a forced decision at $L$, the ensemble probability of a wrong early declaration is at most $(M-1)e^{-\gamma}$. For a fixed book $\C$, set $a_t(\C)=\Pr(\tau>t\given\C)$ for $t<L$. Let $h_{\rm dec}(\C)$ be the sum of the wrong early declaration probability and the error probability of the terminal decoder run on all uninterrupted paths. Then
\begin{subequations}\label{eq:forced}
\begin{align}
 \epsilon_{\C}&\le p_{\rm cs}\sum_{t=1}^{L-1}q^{t-1}a_t(\C)+h_{\rm dec}(\C),\\
 \ell_{\C}&\le b\left[g_1+\sum_{t=1}^{L-1}(g_{t+1}-g_t)a_t(\C)\right].
\end{align}
\end{subequations}
The service inequality requires $q\ge p_{\rm sc}$.
\end{proposition}
\begin{proof}
For fixed outputs, averaging a new factor over the next independent rival block gives one. The product is a nonnegative martingale starting at one. Its maximal inequality and a union over rivals bound early error. For a fixed book, premature stopping in round $t<L$ requires $t-1$ surviving feedback signals and no crossing through $t$, which implies $\tau>t$. Add the wrong early and terminal decisions to bound error. Summing the nonnegative service increments until the first declaration gives the service inequality.
\end{proof}
Shared code selection achieves ensemble averages. A uniform bound on the $a_t$ gives the same service guarantee for every book, so a book with $h_{\rm dec}$ no larger than its mean achieves both bounds.

%% file: channels.tex
\section{Binary-Input AWGN Channel}\label{sec:awgn}
Each round sends $n$ antipodal symbols. Across the first $t$ rounds, $Y[j]=X[j]+Z[j]$ with $X[j]\in\{-\sqrt\rho,+\sqrt\rho\}$ and independent $Z[j]\sim\mathcal N(0,\sigma^2)$. Given $w$, the prefix $Y^t$ has Gaussian density $p_w$ with mean $x_w^{nt}$ and covariance $\sigma^2 I$.

The feedback link uses $n_f$ antipodal repetitions at SNR $\rho_f$ per symbol in unit-variance Gaussian noise. Their normalized sum has variance one and means $\mp\sqrt{n_f\rho_f}$ for \textsc{stop} and \textsc{continue}, respectively. Declaring \textsc{stop} below $\gamma_f$ gives~\cite{ostman}
\begin{gather}
 p_{\rm cs}=Q(\sqrt{n_f\rho_f}-\gamma_f),\\
 p_{\rm sc}=Q(\sqrt{n_f\rho_f}+\gamma_f).
\end{gather}
Here $Q=1-\Phi$ for the standard normal cdf $\Phi$. These rates determine delivery in \eqref{eq:target} and service in \eqref{eq:cost}.

\subsection{Converse}
To apply Theorem~\ref{thm:main} to binary-input AWGN, we need to bound the prefix reward under the Gaussian observation law above.
\begin{corollary}\label{prop:awgn}
For binary-input AWGN, Hamming distances between codeword prefixes determine the pairwise bounds in \eqref{eq:pair}. An upper bound on their weighted sum over the allowed codebooks gives a service lower bound through \eqref{eq:LP}.
\end{corollary}
\begin{proof}
For two prefixes at Hamming distance $d_{\rm H}$, set $\Delta=2\sqrt{\rho d_{\rm H}}/\sigma$. The log likelihood ratio has variance $\Delta^2$ and means $\pm\Delta^2/2$ under $P_w,P_v$, respectively. Integrating where the ratio exceeds $k>0$ gives
\begin{equation}
 D_k(P_w\|P_v)=\Phi(\Delta/2-\log k/\Delta)-k\Phi(-\Delta/2-\log k/\Delta).
\end{equation}
Identical prefixes give $(1-k)_+$ and $k=0$ gives one. Use the pair averages at $k=(M-1)\eta$ to bound \eqref{eq:joint}, keeping the same codebook across rounds. This supplies $h$ in \eqref{eq:row}.

When the prefix is fixed, selected rivals can sharpen the bound. Let $\mathcal D_{wv}=\{j\le nt:x_{wj}\ne x_{vj}\}$. Then
\begin{equation}
 O_{wv}(y)=\frac{p_v(y)}{p_w(y)}
 =\exp\!\left(-\frac{2}{\sigma^2}
             \sum_{j\in\mathcal D_{wv}}x_{wj}y_j\right).
\end{equation}
In \eqref{eq:rival-payoff}, drop the MAP-region indicator and retain selected rivals on the same observation. This gives caps for \eqref{eq:row}. Binary linear codes permit transmitting zero by sign symmetry (Appendix~\ref{app:binary-geometry}).
\end{proof}

\subsection{Achievability}
The receiver declares in the first round in which any codeword crosses the threshold. The true word's crossing time bounds service, while earlier or simultaneous rival crossings can cause errors.
\begin{corollary}\label{cor:awgn-upper}
With iid uniform antipodal symbols, use the matched threshold decoder with score priority. For $q\ge p_{\rm sc}$ it achieves the ensemble bounds
\begin{align}
 \epsilon_{\rm ens}&\le\epsilon_{\rm true}+(M-1)\sum_{t=1}^L q^{t-1}J_t^{\rm score},\label{eq:awgn-error}\\
 \ell_{\rm ens}&\le b\E[g_{\min(\tau,L)}],\label{eq:awgn-service}
\end{align}
where $\tau$ and $J_t^{\rm score}$ use the AWGN score below.
\end{corollary}
\begin{proof}
The product output density gives the matched score
\begin{equation}
 I_t(x^t;y^t)=\sum_{j=1}^{nt}\left[\log 2-
           \log\!\left(1+e^{-2x_jy_j/\sigma^2}\right)\right].
\end{equation}
Its true-word crossing gives $\epsilon_{\rm true}$ and the service bound in Proposition~\ref{prop:crossing}. To evaluate \eqref{eq:score-priority}, draw the output from its marginal, then draw true and rival prefixes independently from the symbol posteriors
\begin{equation}
 \Pr(X[j]=+\sqrt\rho\given Y[j]=y)=
       (1+e^{-2\sqrt\rho\,y/\sigma^2})^{-1}.
\end{equation}
Weight rival events by $e^{-I_t(\bar X^t;Y^t)}$ to recover their probabilities under the independent prior.
\end{proof}
\subsection{Quadratic-residue code}\label{sec:qr-code}
The first two 41-symbol blocks carry an 82-bit quadratic-residue (QR) word to support a round-two decision. It encodes 30 payload bits using the extended binary $[104,52,20]$ code shortened on its final 22 coordinates~\cite[Sec.~III-B]{qr104}. Six further blocks carry fixed payload parities (Appendix~\ref{app:ach}).

In rounds two and three the receiver tests the ML word~\cite{rova}, accepting when the sum of rival odds in the likelihood window falls below the cutoff and continuing if the search budget runs out. Round four requires odds of at least $e^9$ over the runner-up. Round five forces ML.

For \eqref{eq:active}, average $bg_t$ over sampled declarations. Bound early errors by likelihood-window stratification and late errors by weight spectra (Appendix~\ref{app:ach}). QR rival odds cap the first two prefix rewards, giving \eqref{eq:LP} for every suffix (Appendix~\ref{app:binary-geometry}).

\section{Rayleigh Block Fading and Burst Synchronization}\label{sec:ray}
With known timing, $Y=Hx+Z$, with independent $H\sim\CN(0,1)$ and $Z\sim\CN(0,I_n)$ drawn afresh each round. The same fade multiplies pilots and data, giving $P_x=\CN(0,\Sigma_x)$ with $\Sigma_x=I+xx^*$. The likelihood relative to noise is
\begin{equation}\label{eq:rayleigh-k}
 K(x;y)=\frac{1}{1+\|x\|^2}
             \exp\!\left(\frac{|x^*y|^2}{1+\|x\|^2}\right).
\end{equation}
For known timing, $p_w(y^t)=\prod_{r=1}^t K(x_r(w);y_r)$ gives the prefix likelihood relative to noise and hence the rival odds in \eqref{eq:rival-payoff}. On the independent on--off feedback link, $p_{\rm cs}$ sets the delivery weights in \eqref{eq:target} and $p_{\rm sc}=1-p_{\rm cs}^{1/(1+n_f\rho_f)}$~\cite{ostman}. Both rates determine \eqref{eq:cost} and satisfy $1-p_{\rm cs}\ge p_{\rm sc}$.

\subsection{Converse with known timing}
Each candidate block induces a covariance law after averaging over the fade. The pair test measures how well we can distinguish two such laws.
\begin{corollary}\label{prop:fade}
With known Rayleigh timing, the minimum in \eqref{eq:LP} lower-bounds $\ell^*(\epsilon)$ with prefix reward caps from \eqref{eq:pair}. The pair tests depend only on the two energies and squared inner-product magnitude in each block.
\end{corollary}
\begin{proof}
Under $P_x$, whitening and diagonalizing the log ratio in \eqref{eq:rayleigh-k} gives
\begin{equation}
 \log\frac{K(x;Y)}{K(z;Y)}\ \overset{\rm d}{=}\ 
 \log\frac{1+E_z}{1+E_x}+\sum_j\lambda_j G_j,
 \qquad G_j\stackrel{\rm iid}{\sim}\operatorname{Exp}(1),
\end{equation}
Here $E_x=\|x\|^2$, $E_z=\|z\|^2$ and $\lambda_j$ are the eigenvalues of $\Sigma_x^{1/2}\Sigma_z^{-1}\Sigma_x^{1/2}-I$. Only the span of $x,z$ contributes. Sum the independent block log ratios to evaluate \eqref{eq:pair} and bound \eqref{eq:row} over the class.

At equal energy $E$, the covariance ratio on the two-dimensional span has determinant one and trace $2+a$, with $a=(E^2-|x^*z|^2)/(1+E)$. Thus $\lambda^2-a\lambda-a=0$, also in degenerate cases by continuity. For $a>0$, the log ratio under $P_x$ is a difference of exponentials of means $\lambda_+$ and $\lambda_+/(1+\lambda_+)$, with positive root $\lambda_+$. Reflect this law for $P_z$ and integrate the tails to get
\begin{equation}
 D_k(P_x\|P_z)=\sqrt{a/(a+4)}\,k^{-1/\lambda_+},\quad k\ge1 .
\end{equation}
If $a=0$ the laws coincide. With $p$ common pilots and $m$ QPSK symbols, $E=(p+m)\rho$ and $x^*z$ is $\rho$ times the sum of $p$ and the $m$ data phase factors. Appendix~\ref{app:raygeom} uses this geometry to bound the ordered-pair average.
\end{proof}

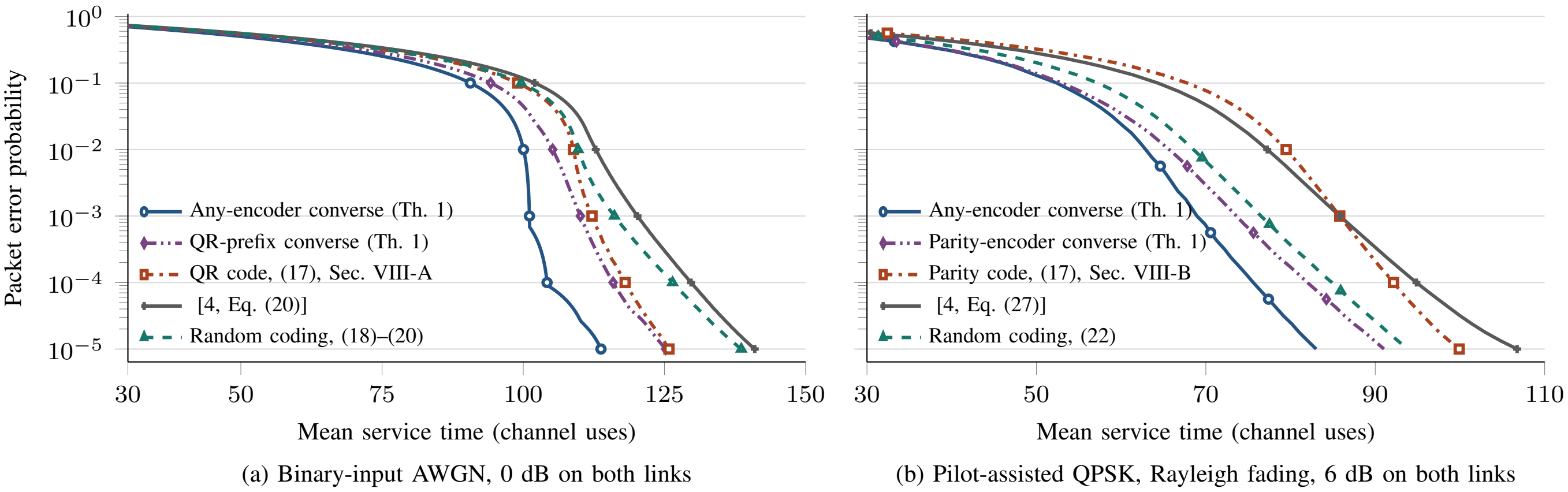
\begin{figure*}[!t]
\centering
\input{figures/service-tradeoffs-group.tex}
\caption{Packet error versus mean service for 30 bits and a 400-use deadline. At fixed error, the gap from the converse to an achievable point bounds redesign savings within the same code class. Initial drops allow service below 50 uses. (a) Fixed feedback detector. The QR receiver time-shares policies. (b) Known timing with six feedback symbols, seven pilots and 37 QPSK symbols. Upper bounds for the parity code, random coding and~\cite[eq.~(27)]{ostman} use 51 error targets.}
\label{fig:service-tradeoffs}
\end{figure*}

\subsection{Achievability with known timing}
For random coding, we score a word by predicting its next data symbol from the pilots and preceding symbols.
\begin{corollary}\label{cor:fade-upper}
With fixed pilots and an iid uniform QPSK ensemble, the predictive threshold decoder with deadline ML achieves, for some codebook,
\begin{align}
 \epsilon &\le p_{\rm cs}\sum_{t<L}q^{t-1}a_t+B_{\rm e}
               +(M-1)[\E(1+a/4)^{-1}]^L,\label{eq:rayleigh-error}\\
 \ell &\le b\big[g_1+\sum_{t<L}(g_{t+1}-g_t)a_t\big],\label{eq:rayleigh-service}
\end{align}
Here $a_t=\Pr(\max_{1\le r\le t}S_r<\gamma)$ is the probability that the true-word score has stayed below threshold through round $t$. The term $B_{\rm e}$ bounds ensemble early wrong declarations, and the affinity expectation uses an iid pair of blocks. One may take $B_{\rm e}=(M-1)e^{-\gamma}$.
\end{corollary}
\begin{proof}
Given pilots and previous candidate symbols $c_j$, the fade posterior has precision $P_i=1+\sum_j|c_j|^2$ and mean $m_i=P_i^{-1}\sum_j c_j^*y_j$. Normalize $\exp(-|y_i-m_i x_i|^2/(1+\rho/P_i))$ over data symbols $x_i$ and multiply to obtain $\pi_r$, which can be averaged over symbol orders. The increment $\log(\pi_r/P_X)$ gives the early error bound of Proposition~\ref{prop:forced}. To evaluate rival events, sample from $\pi_r$ and weight by $e^{-\bar S_t}$ at first crossing. Rotating data and observations preserves the score and noise law, so $a_t$ is the same for every transmitted word. To estimate $a_t$, fix one word and draw independent fades and noise across rounds. On each path, accumulate $\log(\pi_r/P_X)$ for the true word and record its first crossing. The fraction of paths still below threshold through $t$ estimates $a_t$. The block affinity is $\int\sqrt{p_xp_z}=\sqrt{\det\Sigma_x\det\Sigma_z}/\det((\Sigma_x+\Sigma_z)/2)=(1+a/4)^{-1}$. Independence and a union over rivals give the terminal term. Apply \eqref{eq:forced} to a book with $h_{\rm dec}$ no greater than its ensemble bound.
\end{proof}
The matched crossing score in \eqref{eq:crossing} is $\log[\prod_r K(x_r;y_r)/\E\prod_r K(X_r;y_r)]$, with products through round $t$ and expectation over the input law.

\subsection{Quaternary parity code}\label{sec:parity-code}
The Rayleigh code limits decoding work by grouping the payload. Its 15 quaternary digits give two three-digit tags $t_1,t_2$ and three private triples. Set $t_3=-t_1-t_2$ modulo four. Group $g$ encodes its tag and private triple $m_g$ as $m_gG_g$ modulo four, yielding 13, 12 or 12 QPSK symbols~\cite{cyclicgroups} (Appendix~\ref{app:raycode}). Repeat the 37 symbols after seven common pilots each round.

An FFT gives 4096 correlations per group. A two-pass search finds a legal candidate and accepts early if its posterior error bound is at most $10^{-4}$. At the deadline, use local MAP for the first two tags and all private triples, then recover the third tag by parity.

For \eqref{eq:active}, average $bg_t$ over first declarations and bound error by early posterior bounds and deadline pair tests. Lower bounds on the sum of rival odds over legal tag triples cap \eqref{eq:rival-payoff} through round three for the fixed-encoder service bound \eqref{eq:LP} (Appendix~\ref{app:certificates}).

\subsection{Waveform likelihoods with unknown burst timing}\label{sec:burst}
Unknown timing requires averaging the burst likelihood over possible alignments. For continuous time $\xi$ from the nominal burst start, the template at delay $s$ is $x_s(\xi)=x(\xi-s)$. Its energy and correlation $\langle x_s,y\rangle$ in \eqref{eq:rayleigh-k} give $p_{wr}(y_r\given s)$ relative to noise. An orthonormal filter bank preserves these likelihoods if its span contains every candidate shifted waveform.

\begin{corollary}\label{cor:waveform}
For the Rayleigh channel, fix a codebook $\C$ assigning each message a sequence of finite-energy burst waveforms. Fix a guard containing every allowed shifted burst and a feedback law. Let $\ell_{\rm LP}(\epsilon)$ be the minimum in \eqref{eq:LP} for $\{\C\}$. Let $(\epsilon_\gamma,\ell_\gamma)$ be the error and service of an always-active MAP receiver with posterior threshold $\gamma\in[0,1]$ and a forced deadline decision. Then
\begin{equation}\label{eq:waveform-service}
 \ell_{\rm LP}(\epsilon)\le\ell^*(\epsilon)
 \le\inf_{\gamma:\,\epsilon_\gamma\le\epsilon}\ell_\gamma .
\end{equation}
\end{corollary}
\begin{proof}
Compute $\Pi_{\C,t}$ from \eqref{eq:shared-density} or \eqref{eq:fresh-density}. Substitution in \eqref{eq:prefix} gives the rewards for Theorem~\ref{thm:main}. Let $T_\gamma$ be the first round with $\Pi_{\C,t}\ge\gamma$, capped at $L$. By \eqref{eq:active}, $\epsilon_\gamma=1-\E[q^{T_\gamma-1}\Pi_{\C,T_\gamma}]$ and $\ell_\gamma=b\E[g_{T_\gamma}]$. Each threshold meeting the target gives an upper bound.
\end{proof}

The Rayleigh timing experiments use rectangular pulses. In symbol-period units, $x_s(\xi)$ equals symbol $x_j$ on $[s+j-1,s+j)$ and is zero outside the burst. With $\overline{x_j}$ denoting the complex conjugate of symbol $x_j$, the correlation is
\begin{equation}\label{eq:rectangular-correlation}
 \langle x_s,y\rangle=\sum_{j=1}^n \overline{x_j}
                       \int_{s+j-1}^{s+j} y(\xi)\,\mathrm d\xi .
\end{equation}
Changing $s$ moves each integration window along the same observation, as in Fig.~\ref{fig:burst-synchronization}(a).

The numerical converse uses known timing. The parity-code receiver in Section~\ref{sec:exp-timing} rescores proposed words with grid sums for \eqref{eq:shared-density} or \eqref{eq:fresh-density}. We evaluate it via \eqref{eq:active}.

%% file: figures/service-tradeoffs-group.tex
\begin{tikzpicture}
\input{figures/plot-typography.tex}
\pgfplotsset{
  any encoder/.style={tradeBlue,mark=*,mark options={solid,fill=white}},
  explicit code/.style={tradeOrange,dashdotted,mark=square*,mark options={solid,fill=white}},
  random code/.style={tradeGreen,dashed,mark=triangle*,mark options={solid,fill=white}},
  reference bound/.style={black!65,mark=+,mark options={solid}},
  qr prefix/.style={tradePurple,mark=diamond*,mark options={solid,fill=white},
    dash pattern=on 4pt off 1.5pt on 0.8pt off 1.5pt on 0.8pt off 1.5pt},
}
\begin{groupplot}[paper axis,
  group style={group size=2 by 1,horizontal sep=20pt,y descriptions at=edge left},
  scale only axis,width=0.428\textwidth,height=1.57in,
  ymode=log,ymin=6.4e-6,ymax=1.1,ytick={1e-5,1e-4,1e-3,1e-2,1e-1,1},
  ylabel={Packet error probability},xlabel={Mean service time (channel uses)},
  minor y tick num=0,
  ymajorgrids,
  title style={font=\footnotesize,at={(0.5,0)},anchor=north,yshift=-36pt},
  legend style={at={(0.012,0.010)},anchor=south west},
]
\nextgroupplot[title={(a) Binary-input AWGN, 0 dB on both links},
  every axis plot/.append style={mark indices={1,241,481,721,961,1201}},
  xmin=30,xmax=150,xtick={30,50,75,100,125,150}]
\addplot[any encoder] table[x=converse,y=error] {figures/biawgn-service.dat};
\addlegendentry{Any-encoder converse (Th.~\ref{thm:main})}
\addplot[qr prefix]
  table[x=qr_lower,y=error] {figures/biawgn-service.dat};
\addlegendentry{QR-prefix converse (Th.~\ref{thm:main})}
\addplot[explicit code] table[x=qr,y=error] {figures/biawgn-service.dat};
\addlegendentry{QR code, \eqref{eq:active}, Sec.~\ref{sec:exp-gaussian}}
\addplot[reference bound] table[x=marginal_upper,y=error] {figures/biawgn-service.dat};
\addlegendentry{\cite[Eq.~(20)]{ostman}}
\addplot[random code] table[x=score_upper,y=error] {figures/biawgn-service.dat};
\addlegendentry{Random coding, \eqref{eq:crossing}--\eqref{eq:score-priority}}
\nextgroupplot[title={(b) Pilot-assisted QPSK, Rayleigh fading, 6 dB on both links},
  every axis plot/.append style={mark indices={1,19,27,35,43,51}},
  xmin=30,xmax=110,xtick={30,50,70,90,110}]
\addplot[any encoder] table[x=converse,y=error] {figures/rayleigh-service.dat};
\addlegendentry{Any-encoder converse (Th.~\ref{thm:main})}
\addplot[qr prefix] table[x=parity_lower,y=error] {figures/rayleigh-service.dat};
\addlegendentry{Parity-encoder converse (Th.~\ref{thm:main})}
\addplot[explicit code] table[x=explicit,y=error] {figures/rayleigh-service.dat};
\addlegendentry{Parity code, \eqref{eq:active}, Sec.~\ref{sec:exp-rayleigh}}
\addplot[reference bound] table[x=reference,y=error] {figures/rayleigh-service.dat};
\addlegendentry{\cite[Eq.~(27)]{ostman}}
\addplot[random code] table[x=random,y=error] {figures/rayleigh-service.dat};
\addlegendentry{Random coding, \eqref{eq:forced}}
\end{groupplot}
\end{tikzpicture}

%% file: results.tex
\section{Experiments}\label{sec:results}
For binary-input AWGN and Rayleigh fading, we compare explicit codes and random coding with the converse to bound service savings at matched error targets. The Rayleigh study also varies symbol allocation, feedback noise and burst timing. We send 30-bit packets in at most eight rounds~\cite{ostman}, counting forward, feedback and guard uses in every round reached.

\subsection{Binary-Input AWGN}\label{sec:exp-gaussian}
Figure~\ref{fig:service-tradeoffs}(a) compares codes at 0~dB on both links, with 41 forward and nine feedback symbols per round and feedback threshold $-1.65$. At $10^{-5}$ packet error, the earlier random-coding bound~\cite[eq.~(20)]{ostman} gives 141.00 uses, and score priority lowers it to 138.62.

The explicit QR code achieves 125.805 uses and improves on both. The all-encoder converse gives 113.762 uses, while fixing the first 82 symbols of each word raises the lower bound to 125.2258. Thus the QR code leaves at most 12.043 uses to save with a different encoder, and at most 0.580 with the prefix fixed.

\subsection{Rayleigh fading with known timing}\label{sec:exp-rayleigh}
At 6~dB on both links and $10^{-5}$ failure, the parity code of Section~\ref{sec:parity-code} achieves 99.911 uses on the original $6/7/37$ layout (feedback/pilots/data). Fig.~\ref{fig:service-tradeoffs}(b) shows the 91.032-use lower bound for any receiver and stationary detector using this encoder. Improving the receiver and detector within this class can save at most 8.879 uses.

On the same layout, random coding with iid QPSK averages both predictive orders for early decoding and forces noncoherent ML at the deadline. It achieves 93.85 uses against 106.75 from the printed bound~\cite[eq.~(27)]{ostman}.\footnote{The \href{https://github.com/infotheorychalmers/vlsf-bounds/blob/566d41dbcb022044e0af7dc1e2c66f155dea8a3f/Classes/Rayleigh.m\#L34-L36}{released MATLAB code} omits the square on residual magnitudes in the denominator of~\cite[eq.~(26)]{ostman}. We use the squared magnitudes as printed.} The all-encoder converse gives 83.0268 uses. Thus changing the decoding rule recovers 12.90 uses in the random-coding bound, and the original layout still leaves a 10.83-use gap.

\begin{figure}[!t]
\centering\includegraphics[width=\columnwidth]{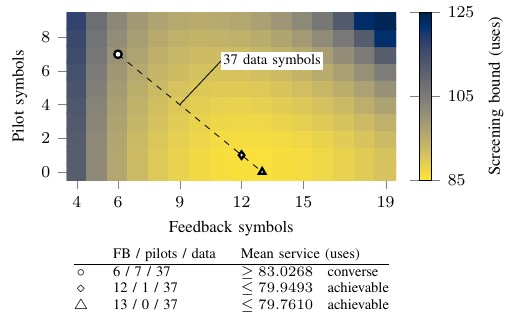}
\caption{Allocation of a 50-symbol Rayleigh round at 6~dB on both links, known timing and packet error $10^{-5}$. Color shows the screening upper bound. Along the dashed line, each pilot moved to feedback preserves all 37 data symbols. The markers compare achievable service on two new layouts with the lower bound on the original layout.}\label{fig:allocation-map}
\end{figure}

Figure~\ref{fig:allocation-map} varies how the same 50 slots are divided at 6~dB with known timing. Along the dashed line, each pilot moved to feedback leaves all 37 data symbols in place. Moving six slots cuts missed ACKs from 34.90\% to 20.13\%, while the bound on the probability that the true word has not crossed by round one rises only from 29.03\% to 29.73\%. Moving all seven slots gives fewer than 80 uses, whereas the converse requires at least 83 on the original layout for any encoder with a stationary detector. The lower bound applies to the original split. The new split shows that using those slots for feedback can save more service than using them for pilots.

To isolate the feedback penalty, keep all six feedback slots and compare noisy and perfect delivery at 10~dB. The same forward layout and $10^{-5}$ target require at least 61.3731 uses with noisy feedback, while perfect feedback achieves 56.2150 (Appendix~\ref{app:certificates}). The 5.158-use separation applies even when the noisy system can redesign its encoder and stationary detector.

\subsection{Reliability and service with unknown timing}\label{sec:exp-timing}
The two-symbol guard gives 52 uses per round. Delay is uniform on $[0,2]$ symbol periods, shared by packet or redrawn by burst. For the parity code, the receiver proposes words at half-symbol offsets and rescores at quarter-symbol offsets. It selects a common alignment for shared delay and one per burst for fresh delay. Feedback uses 10~dB and $p_{\rm cs}=10^{-5}$.

\begin{figure}[!t]
\centering\includegraphics[width=\columnwidth]{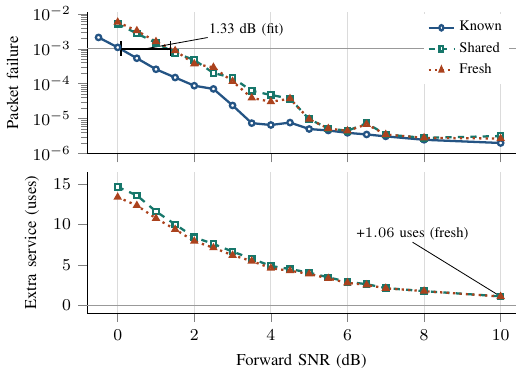}
\caption{Timing acquisition with the seven-pilot code and a common guard. The upper panel shows estimated packet failure and the fitted SNR penalty at $10^{-3}$. The lower panel shows estimated additional service over known timing at the same forward SNR. Feedback SNR is 10~dB.}\label{fig:guarded-snr}
\end{figure}

In the upper panel of Fig.~\ref{fig:guarded-snr}, known timing meets the $10^{-3}$ packet-error target at 1~dB forward SNR, while shared and fresh delays both miss it. The fitted crossings put fresh timing 1.33~dB above known timing at that target.

The lower panel compares mean service at the same forward SNR and with the same guard. At 1~dB, either unknown-delay receiver uses about 11 more channel uses than the known-timing receiver. At 10~dB, all three cases meet $10^{-5}$, and fresh timing adds an estimated 1.06 uses. Shared and fresh timing give similar service estimates. About 85\% of packets are decoded on the first burst at 10~dB, before a shared delay can help the receiver pool timing evidence across bursts. Thus the main contrast in Fig.~\ref{fig:guarded-snr} is between knowing the timing and having to estimate it.

\section{Conclusion}
With noisy stop feedback, a false acknowledgment can lose a packet, and a missed one can keep the transmitter busy after decoding. For a given error target and deadline, we bound the minimum mean transmitter service, the average channel uses spent per packet until transmission ends. The converse combines tests of early receiver decisions with the feedback law. Refined random coding and explicit codes give upper bounds. The gaps show where redesign can still save service.

For 30-bit packets with an eight-round deadline at $10^{-5}$ error, the binary quadratic-residue code beats the random-coding bound at 0~dB on both links. Fixing the first 82 symbols of each codeword, the layout and the feedback detector leaves at most 0.580 uses to save (Fig.~\ref{fig:service-tradeoffs}(a)).

In Rayleigh fading with known timing at 6~dB on both links, predictive decoding lowers the earlier random-coding bound by 12.90 uses. The explicit parity code is about six uses above the improved bound. Moving pilots to feedback achieves fewer than 80 uses, whereas the original layout requires at least 83 with a stationary detector. On the original layout at 10~dB on both links, perfect feedback saves at least 5.158 uses, even allowing the noisy system to redesign its encoder and stationary detector.

Both bounds handle shared and independently redrawn burst delays. For the tested parity receiver, independently redrawn delays cost forward SNR at fixed reliability and channel uses at fixed SNR (Fig.~\ref{fig:guarded-snr}). Whether the measured timing cost is unavoidable remains open.

%% file: appendices.tex
\section{Binary geometry}\label{app:binary-geometry}
To list QR rivals, select 30 independent coordinates in decreasing order of reliability and re-encode flips of their hard decisions. One-sided Hoeffding limits from 65536 paths per prefix, with up to two flips at 41 symbols or three at 82, cover the tested prices with probability 0.999. At $10^{-5}$, the QR converse grants correct decoding at round three and uses three rows of \eqref{eq:row}. The triples $(t,I,10^6/(1+\eta))$ are $(1,\{1\},450)$, $(2,\{2\},105)$ and $(2,\{1,2\},120)$. Their caps are 0.002449348, 0.516508354 and 0.525470296. The first is deterministic. The second and third use up to five flips on 262144 fresh paths and simultaneous 99\% empirical Bernstein limits. Together both samples cover the QR lower curve with probability at least 0.989.

For the all-encoder converse, the labels with no rival within distance six have disjoint radius-three Hamming balls. Thus at least $1-2^{11}/\sum_{j=0}^3\binom{41}{j}$ of the labels have a rival within six. Retaining one such rival in \eqref{eq:rival-payoff} rules out positive reward wherever its odds exceed $1/\eta$. The one-sided bound from 524288 paths gives a cap of 0.001618448360 at $10^6/(1+\eta)=700$.

At 82 symbols, combine two tests at prices $10^6/(1+\eta)=205,240$ with weight $2086138814598102/5037277572815320$ on the first. The same Hamming-distance spectrum supplies both tests. Bounds on spherical-cap counts control how often a rival can occupy each of the first four angular ranks. The weighted reward cap is 0.783688 for either choice $(\{2\},\{1,2\})$ or $(\{1,2\},\{1,2\})$ of the two sets of declaration rounds in \eqref{eq:row}. The first- and second-round caps have joint coverage 0.999.

The round-three test uses the auxiliary output density proportional to $e^{-y^2/2}\cosh^2(y/2)$ per symbol. A correct declaration by round three has auxiliary probability at most $1/M$. Let $Z_3$ be the likelihood ratio through round three and set $H=\min(1,\gamma/Z_3)$. Given the first two rounds and true message (history $\mathcal H_2$), an earlier wrong declaration is fixed. Charge it $\delta$ and charge at least $H$ otherwise. Conditional on activation the resulting lower bound is $\E\min(\delta,\E[H\given\mathcal H_2])-\gamma/M$. At $\delta=0.164625$ and $\gamma=e^{8.8}$, directed convolution gives
\begin{equation}\label{eq:awgn-committed-errors}
 D+p_3^{\rm w}+\delta(p_1^{\rm w}+p_2^{\rm w})
 \ge (1-d)9.455098630\times10^{-6}.
\end{equation}
Here $D$ is the mass undecided after round three, granted correct decoding in round four in the service calculation.

\section{Rayleigh geometry}\label{app:raygeom}
For independent uniformly drawn words $X,X'$ in one block, $\E|X^*X'|^2=\tr[(\E XX^*)^2]$. Fixed pilot energy $E_p$ and $m$ data symbols of total energy $E_d$ give a lower bound $E_p^2+E_d^2/m$ by dropping cross terms and applying Cauchy--Schwarz to the data eigenvalues. Removing equal-label pairs bounds the mean of $a$ in Corollary~\ref{prop:fade}. For the pair divergence $D(a)$, we use the affine upper bound $D(a)\le sa+\max_u[D(u)-su]$ for a chosen slope $s$, maximizing over the finite QPSK phase compositions.

An additional angular test uses the noise law $Q$ as auxiliary. Under $Q$, for $t$ blocks of dimension $n$ and energy $E$, the total energy $R$ and the fraction $Z$ in the $t$ signal directions are independent, with $Z\sim\mathrm{Beta}(t,(n-1)t)$. The likelihood is $e^{ERZ/(1+E)}/(1+E)^t$. At fixed $R$, auxiliary declaration mass $v$ gives mass $v/M$ to correct decisions and $(1-1/M)v$ to wrong ones. Integrate the upper likelihood quantiles over the first mass and subtract $\eta$ times the lower quantiles over the second. Maximizing over $v$ before averaging over $R$ gives a code-independent bound for \eqref{eq:row}.

\section{Numerical bounds and confidence limits}\label{app:certificates}
For $Bz\le v$ and $0\le z\le1$, minimizing the Lagrangian over the box gives the service lower bound $-y^\top v+\sum_i\min(0,f_i+(B^\top y)_i)$ for any $y\ge0$, where $f$ is the cost vector. In each Rayleigh detector cell use survival at its left endpoint and service at its right, since both decrease with $p_{\rm cs}$. The minimum cell certificate covers every feasible detector.

\emph{Reference Rayleigh layout at 6~dB.} For the all-encoder converse in Fig.~\ref{fig:service-tradeoffs}(b), we apply the pair and angular tests through round three. For the parity encoder, expand the log odds around the transmitted word and drop the nonnegative squared correlation differences to sum the remaining linear terms over legal tag triples. Restoring those differences for selected rivals tightens the odds lower bound. On 16384 paths the one-sided Hoeffding margin $\sqrt{\log(45/0.001)/(2\cdot16384)}$ covers three prefixes and 15 prices jointly.

The upper curves in the same panel have joint coverage 0.99. We bound true-word tails and tilted rival crossings with binomial limits across 81 thresholds. For the parity code, binomial limits on a randomized early posterior error bound cover the early wrong mass. Local pair tests bound terminal errors.

\emph{Cost of noisy feedback at 10~dB.} On the same $6/7/37$ layout we reserve all six feedback symbols even with perfect delivery. At price 4000, the pair bound with slope $D'(\mu)$ at $\mu=\frac{M}{M-1}(440^2-70^2-3700)/441$ gives $\mathcal R_{\C}(1,4000)\le0.928744677900$. The conditional failure lower bound $(1-0.928744677900)\min(p_{\rm cs},1/4001)$ forces $p_{\rm cs}\le0.000140341$. We apply the pair and angular bounds through round three over 1125 detector cells covering $[0,0.0001404]$. With perfect feedback, the two-order predictive score at threshold 26.75 gives noncrossing counts $(14776,758,30,1,0,0,0)$ on 131072 true paths. Of 131072 tilted rival paths, 406 passed the highest-score crossing and Bernoulli tests, the latter with probability $e^{26.75-\bar S_{\bar\tau}}$. With one-sided binomial tails $0.0025/(81\cdot7)$ and $0.0025/81$, scale the rival limit by $(M-1)e^{-26.75}$ and add the terminal ML affinity bound $6.884\times10^{-8}$ (rounded up). With activation 0.999999810042 the unrounded bounds give at most $10^{-5}$ failure and 56.214984 uses.

\section{QR encoder and likelihood-window receiver}\label{app:ach}
Take all 103 cyclic shifts of the nonzero quadratic-residue indicator modulo 103 in order, starting at zero. Append a parity bit to each row. Eliminate over $\mathbb F_2$ in shift order, pivoting on the largest nonzero coordinate. The 30 stored rows with pivots below 82, in increasing pivot order, form the payload basis. Send positions $0,\ldots,81$ in order. NumPy generates the next 246 parity masks with \texttt{default\_rng(830043).integers(1,2**30,246)}, bit zero indexing the first basis row.

In rounds two and three the receiver sums rival odds above $e^{-18}$ and $e^{-10.7}$, with a cap of six and twenty million search nodes, respectively. The round-two odds cutoff is $1.10\times10^{-4}$ with probability $8901393/12500000$ and $1.06\times10^{-4}$ otherwise. The round-three cutoff is $10^{-4}$. Translating the binary code translates hard decisions and preserves each mismatch mask, likelihood, and verification node count. Thus validation can transmit zero. For the event $D_0$ that round two declares zero, omitted wrong mass is $\sum_{v\ne0}P_v(D_0,\log(p_v/p_0)<-18)$. Sampling from the corresponding Gaussian halfspaces under the rival laws, weighted by their masses, bounds this term. Stratified Bernstein limits on the in-window wrong mass and continuation, tilted binomial limits at round three, and union bounds from the late prefixes' weight spectra give 99\% joint coverage. The two cutoff policies bound error by $9.8102823\times10^{-6}$ and $1.00766981\times10^{-5}$ and service by 125.892134 and 125.769768. Mixing gives the stated endpoint with the unrounded bounds.

\section{Rayleigh code generators}\label{app:raycode}
Group $g$ encodes its three tag digits followed by its three private digits as $m_g G_g$ modulo four, with $m_g$ a row vector. Each string is one generator row.
\begin{equation}
\begin{array}{ccc}
G_1 & G_2 & G_3\\
\mathtt{0101003302123} & \mathtt{303022301333} & \mathtt{203332320333}\\
\mathtt{0123002300113} & \mathtt{233013110031} & \mathtt{202130103002}\\
\mathtt{1120003113020} & \mathtt{332301021122} & \mathtt{333030232320}\\
\mathtt{2030001111212} & \mathtt{122212203101} & \mathtt{320233313032}\\
\mathtt{2103300013220} & \mathtt{102310100231} & \mathtt{333210122111}\\
\mathtt{3211311311011} & \mathtt{331201313202} & \mathtt{330301333113}\\
\end{array}
\end{equation}